\documentclass[symmetry,review,moreauthors,pdftex]{Definitions/mdpi}
\usepackage{pgfplots}
\pgfplotsset{compat=1.18}
\usepackage{tabularx}
\newcolumntype{Y}{>{\raggedright\arraybackslash}X}
\usepackage{siunitx}
\usepackage{bm}
\usepackage{amsfonts}
\usepackage{upgreek}

\firstpage{1} 
\pubvolume{1}
\issuenum{1}
\articlenumber{0}
\pubyear{2026}
\copyrightyear{2026}
\datereceived{ } 
\daterevised{ } 
\dateaccepted{ } 
\datepublished{ } 

\Title{The Isovector Scalar Resonance $a_0(1710)$: Experimental Status, Theoretical Interpretations, and Search Strategies}

\Author{En Wang\,$^{1,*}$, De-Min Li\,$^{1}$, Ju-Jun Xie\,$^{2,3,4}$,
Li-Sheng Geng\,$^{5,4,6,7}$,  Wei-Hong Liang\,$^{8}$, Chu-Wen Xiao\,$^{8}$, and Bing-Song Zou\,$^{9}$}

\address{%
$^{1}$ \quad School of Physics, Zhengzhou University, Zhengzhou 450001, China;
wangen@zzu.edu.cn (E.W.); lidm@zzu.edu.cn (D.-M.L.)\\
$^{2}$ \quad State Key Laboratory of Heavy Ion Science and Technology, Institute of Modern Physics, Chinese Academy of Sciences, Lanzhou 730000, China;
xiejujun@impcas.ac.cn\\
$^{3}$ \quad School of Nuclear Science and Technology, University of Chinese Academy of Sciences,
Beijing 100049, China\\
$^{4}$ \quad State Key Laboratory of Heavy Ion Science and Technology, Institute of Modern Physics, Chinese Academy of Sciences, Lanzhou 730000, China \\
$^{5}$ \quad School of Physics, Beihang University, Beijing 100191, China; lisheng.geng@buaa.edu.cn\\
$^{6}$ \quad Sino-French Carbon Neutrality Research Center, \'{E}cole Centrale de P\'{e}kin/School
of General Engineering, Beihang University, Beijing 100191, China
$^{7}$ \quad Peng Huanwu Collaborative Center for Research and Education, Beihang University, Beijing 100191, China
$^{8}$  \quad Department of Physics, Guangxi Normal University, Guilin 541004, China;
liangwh@gxnu.edu.cn (W.-H.L.); xiaocw@gxnu.edu.cn (C.-W.X.)\\
$^{9}$ \quad Department of Physics, Center for High Energy Physics, State Key Laboratory of Low Dimensional Quantum Physics, Tsinghua University, Beijing 100084, China;
zoubs@mail.tsinghua.edu.cn}

\corres{Correspondence: wangen@zzu.edu.cn}

\abstract{The isovector scalar meson $a_0(1710)$, with quantum numbers $I^G(J^{PC})=1^-(0^{++})$, is one of the least understood light scalar mesons above 1~GeV. Its existence was first claimed in the decay $\eta_c\to\eta\pi^+\pi^-$ by the {\it BABAR} Collaboration, and was inferred indirectly from the isospin structure of the $K_S^0K_S^0$ channels in the precess $D_s^+\to f_0/a_0(1710)\pi^+\to K_S^0K_S^0\pi^+$ by the BESIII Collaboration.
It has been established in two other independent amplitude analyses: the decay $D_s^+\to K_S^0K^+\pi^0$ by the BESIII Collaboration and the process $\eta_c \to K_S^0 K \pi$ in $B$ decay by the LHCb Collaboration. These experimental measurements, however, do not agree with each other, where the reported masses span $1704$ to $1817$~MeV and the widths $97$ to $140$~MeV, a spread comparable to the widths themselves. This review collects the experimental determinations and examines what they imply for the internal structure of the state. We compare the three principal theoretical pictures---the conventional $q\bar{q}$ quark-model assignment, the compact tetraquark interpretation, the $K^*\bar K^*$ molecular or dynamically generated picture. We then organise the proposed production channels by category
(charmed-meson weak decays, charmonium decays, two-photon fusion, hadroproduction, and $B$ decays), indicate which have already been measured and 
which remain predictions, and identify the observables that can discriminate between the interpretations. The review closes with the prospects at BESIII, Belle~II, STCF, and LHCb.}

\let\linenumbers\relax
\begin{document}
\section{Introduction}
\label{sec:intro}

Quantum chromodynamics (QCD) in the low-energy region  is the least controlled
corner of  the Standard Model. Nowhere is this more visible than in the
scalar sector, where the lightest degrees of freedom are not weakly
interacting constituent quarks but the strongly interacting Goldstone
bosons and their scalar partners. The light scalar mesons are therefore
 a laboratory for nonperturbative QCD, and the Review of Particle Physics (RPP)
devotes a separate review chapter to their spectroscopy~\cite{ParticleDataGroup:2026mpi}.
That chapter records a sector that is rich in states and poor in
consensus: below 1~GeV the assignment of the $f_0(500)$ (the $\sigma$),
the $K_0^*(700)$ (the $\kappa$), the $f_0(980)$, and the $a_0(980)$ is
still debated, while above 1~GeV the isoscalars $f_0(1370)$,
$f_0(1500)$, and $f_0(1710)$ coexist with the isovector $a_0(1450)$ and
the strange $K_0^*(1430)$~\cite{ParticleDataGroup:2026mpi,Klempt:2007cp,Close:2002zu}. The
sub-GeV sector has been reviewed in detail elsewhere, and we refer to those reviews for the sub-GeV discussion and restrict our attention here on the region above 1~GeV.

Three pictures have been proposed for the light scalar mesons below 1~GeV. In the
tetraquark picture of Jaffe~\cite{Jaffe:1976ig}, the lightest scalar nonet
is built from two quarks and two antiquarks, which naturally inverts the
mass ordering within the nonet. In the molecular picture of
Weinstein and Isgur~\cite{Weinstein:1990gu}, the $f_0(980)$ and $a_0(980)$
are $K\bar K$ bound states lying just below the $K\bar K$ threshold. In the
chiral-unitary approach~\cite{Oller:1997ti,Oller:1998hw,Boglione:2002vv,Dai:2019zao,Yao:2020bxx},
the same states arise as poles of the meson-meson scattering amplitude generated dynamically from the interaction of pseudoscalar pairs, with the
hidden-gauge Lagrangian of Bando, Kugo and Yamawaki providing the
vector--vector interaction in the adjacent channel~\cite{Bando:1987br}.
In practice, these three pictures are not mutually exclusive, and the
RPP review presents them side by side rather than adjudicating
among them.

Above 1~GeV, the constituent-quark model has traditionally served as the organizing principle. In the relativized quark model of
Godfrey and Isgur~\cite{Godfrey:1985xj} and in the $^3P_0$ decay
approach~\cite{Barnes:1996ff}, the $1\,^3P_0$ nonet contains the
$f_0(1370)$, the $a_0(1450)$, and the $f_0(1710)$, with the $f_0(1710)$
being dominantly strange ($s\bar s$); this assignment is consistent with
the observed decay pattern, since the $f_0(1710)$ decays mainly to
$K\bar K$~\cite{ParticleDataGroup:2026mpi}.
A second radial excitation of the same nonet, $2\,^3P_0$, is then
expected in the 1.7--1.9~GeV region, and its members should be broad
because the $^3P_0$ decay amplitude grows with the available phase
space~\cite{Barnes:1996ff,Wang:2017pxm}.

The alternative to the quark-model assignment is that one of the
isoscalars is not a quark--antiquark state at all. Quenched lattice QCD places the lightest scalar glueball at
1.6--1.8~GeV~\cite{Morningstar:1999rf,Chen:2005mg}, precisely where the
$f_0(1500)$ and $f_0(1710)$ lie. Amsler and Close argued that the
$f_0(1500)$ contains a large glueball component~\cite{Amsler:1995td}. 
 A glueball is a flavour singlet and has no isovector partner. Hence, if the
$f_0(1710)$ were an almost pure glueball, there should be no
$a_0$ state degenerate with it in mass, whereas if the $f_0(1710)$ is
the $s\bar s$ member of a quark-model nonet, an isovector partner at
approximately the same mass is obligatory. The existence, mass, and
width of the $a_0(1710)$ therefore constitute a direct experimental
constraint on the glueball content of the $f_0(1710)$~\cite{Klempt:2007cp,Klempt:1998xk}.

This is what makes the $a_0(1710)$ interesting beyond its own
spectroscopy, and it explains why this state was discussed theoretically
long before it was observed experimentally. 
Several theoretical frameworks anticipated such a state: 
in the hidden-gauge unitary approach, the $K^*\bar K^*$ interaction generates an isovector scalar pole close to 1.78~GeV~\cite{Geng:2008gx}; the spin--flavour symmetric
coupled-channel model of Garc\'ia-Recio and collaborators generates a state near 1.76~GeV~\cite{Garcia-Recio:2010enl,Garcia-Recio:2013uva}; the $2\,^3P_0$
quark model puts the corresponding state near 1.74~GeV with a total
width of a few hundred MeV~\cite{Wang:2017pxm}; and the compact
tetraquark picture assigns it to a four-quark multiplet~\cite{Jaffe:1976ig,Achasov:2023izs}.
The molecular picture of Ref.~\cite{Geng:2008gx} is also adopted in Ref.~\cite{Du:2018gyn}, where dispersion relations are used; in the valid region of the approach~\cite{Molina:2019rai}, a state with mass and width similar to those in Ref.~\cite{Geng:2008gx} is generated.
The predictions agree on the existence of an isovector scalar in the
neighborhood of 1.7--1.8~GeV, but disagree substantially on its width,
its dominant decay channels, and its relation to the
$f_0(1710)$. These disagreements are the subject of this review.

Experimentally, the $a_0(1710)$ state was first claimed in the $\eta\pi^+\pi^-$ Dalitz analysis of two-photon
produced $\eta_c$ by {\it BABAR}~\cite{BaBar:2021fkz}.  In the Dalitz analyses of $D_s^+\to f_0(1710)\pi^+$, the interference pattern between the $K^+K^-$ and $K_S^0K_S^0$ decay modes of the $f_0(1710)$
requires an isovector contribution with a relative branching ratio an order of magnitude larger than isospin symmetry would
predict~\cite{ParticleDataGroup:2026mpi,BESIII:2021anf,BESIII:2020ctr}.
Direct observations followed
in another two channels: the $K_S^0K^+\pi^0$~\cite{BESIII:2022npc}
final states of the $D_s^+$ decay by the BESIII Collaboration, and the $K_S^0K\pi$ Dalitz analysis
of the $\eta_c$ decay process in $B$ decay by the LHCb Collaboration~\cite{LHCb:2023evz}. The four determinations are mutually inconsistent at the level of the widths, and one of them differs from the others in mass by more than $100$~MeV. Reconciling these numbers, or establishing that they correspond to more than one state, is the central experimental question of the field.

The present review is organized as follows. Section~\ref{sec:exp}
collects the experimental determinations, compares them in a common
frame, and explains why it is difficult to interpret the apparent disagreement in terms of a single Breit–Wigner resonance.
Section~\ref{sec:theory} examines the theoretical interpretations one
by one---quark model, tetraquark, molecular/dynamically generated. Section~\ref{sec:prod}
classifies the production processes that have been proposed as
search channels, distinguishing those already measured from those still
to be tested. Section~\ref{sec:outlook} summarizes the consensus and the
open questions and lists the measurements that the BESIII, Belle~II, STCF,
and LHCb Collaborations can perform.

\section{Experimental Status}
\label{sec:exp}
\subsection{First observation of the {\it BABAR} Collaboration: \texorpdfstring{$\eta_c\to\eta\pi^+\pi^-$}{eta_c to eta pi pi}}

The first direct determination came from the {\it BABAR} Collaboration, in a study of
two-photon production of the $\eta_c$ and its decays to $\eta\pi^+\pi^-$
(with $\eta\to\gamma\gamma$ and $\eta\to\pi^+\pi^-\pi^0$), $\eta'\pi^+\pi^-$, and $\eta'K^+K^-$~\cite{BaBar:2021fkz}. An unbinned
Dalitz-plot analysis of the $\eta\pi^+\pi^-$ sample required a new
isovector resonance, denoted $a_0(1700)$ (see Fig.~18 (d) of Ref.~\cite{BaBar:2021fkz}), decaying to $\eta \pi$,
with mass and width
\begin{equation}
m_{a_0(1700)} = 1704\pm5_{\mathrm{stat.}}\pm2_{\mathrm{syst.}}~\mathrm{MeV},
\qquad
\Gamma_{a_0(1700)} = 110\pm15_{\mathrm{stat.}}\pm11_{\mathrm{syst.}}~\mathrm{MeV}.
\label{eq:babar}
\end{equation}

\subsection{BESIII Collaboration: \texorpdfstring{$K_S^0K_S^0\pi^+$}{K0S K0S pi+} and \texorpdfstring{$K_S^0K^+\pi^0$}{K0S K+ pi0}}

For the process $D_s^+\to f_0(1710)\pi^+$~\cite{ParticleDataGroup:2026mpi,BESIII:2021anf}, the $f_0(1710)$ decays into both $K^+K^-$ and $K_S^0K_S^0$. Since the $f_0(1710)$ is an isoscalar state, its two kaon decay modes are related by isospin, and the ratio of the corresponding partial widths is fixed up to phase space. The measured ratio in the $D_s^+$ decays is roughly an order of magnitude larger than this expectation, which can  be accommodated if an isovector amplitude interferes with the isoscalar amplitude in one of the two channels. The effect provides a diagnostic signature precisely because it originates from interference: a pure isoscalar amplitude cannot produce it, and the sign of the required interference fixes the relative phase of the two amplitudes.

The BESIII Collaboration performed an amplitude analysis of $D_s^+\to K_S^0K_S^0\pi^+$ using $6.32$~fb$^{-1}$ of
$e^+e^-$ annihilation data at $\sqrt s=3.773$~GeV~\cite{BESIII:2021anf}.
The nominal fit requires, besides the reference $K^*(892)^+$ amplitude,
a scalar amplitude denoted $S(1710)$ with mass and width
\begin{eqnarray}
m_{S(1710)} &=& 1.723\pm0.011_{\mathrm{stat.}}\pm0.002_{\mathrm{syst.}}~\mathrm{GeV}, \nonumber \\
\Gamma_{S(1710)} &=& 0.140\pm0.014_{\mathrm{stat.}}\pm0.004_{\mathrm{syst.}}~\mathrm{GeV},
\label{eq:bes3kk}
\end{eqnarray}
is also needed. The fit fraction of the $S(1710)$ state is $(46.3\pm4.0\pm1.2)\%$, and its statistical significance is above $10\sigma$. The corresponding branching fraction is $\mathcal B(D_s^+\to K_S^0K_S^0\pi^+) = (0.68\pm0.04\pm0.01)\%$~\cite{BESIII:2021anf}. 

As suggested by Refs.~\cite{Dai:2021owu,Zhu:2022wzk,Wang:2022pin}, the BESIII Collaboration analysed the $D_s^+\to K_S^0K^+\pi^0$ decay and reported
an $a_0$-like state in the $K_S^0 K^+$ channel~\cite{BESIII:2022npc}:
\begin{equation}
m_{a_0} = 1817\pm8_{\mathrm{stat.}}\pm20_{\mathrm{syst.}}~\mathrm{MeV},
\qquad
\Gamma_{a_0} = 97\pm22_{\mathrm{stat.}}\pm15_{\mathrm{syst.}}~\mathrm{MeV},
\label{eq:bes3kkpi0}
\end{equation}
with a fit fraction of $(23.6\pm3.4\pm2.0)\%$, a significance above
$10\sigma$, and an intermediate branching fraction
$\mathcal B(D_s^+\to a_0(1710)^+\pi^0)\times
\mathcal B(a_0(1710)^+\to K_S^0K^+) = (3.44\pm0.52\pm0.32)\times10^{-3}$
~\cite{BESIII:2022npc}. The projections are shown in Fig.~2 of Ref.~\cite{BESIII:2022npc}; the excited $a_0$ state appears as the enhancement near 1.8~GeV, close to the kinematic boundary of the $K_S^0K^+$ system in this three-body decay.

\subsection{LHCb Collaboration: \texorpdfstring{$\eta_c\to K_S^0K\pi$}{eta_c to K0S K pi} in \texorpdfstring{$B$}{B} Decays}

The most recent determination comes from the LHCb Collaboration, which studied
the $B^+\to (K_S^0K\pi)K^+$ decay and analysed the $K_S^0K\pi$ system in the
$\eta_c(1S)$ and $\eta_c(2S)$ regions~\cite{LHCb:2023evz}. The amplitude
model includes $K^*(892)$, $K_0^*(1430)$, $K_0^*(1950)$, and an
$a_0(1700)$ component (see Fig.~29 of Ref.~\cite{LHCb:2023evz}), 
 and the latter is found to be significant, leading to the values:
\begin{equation}
m_{a_0(1700)} = 1736\pm10_{\mathrm{stat.}}\pm12_{\mathrm{syst.}}~\mathrm{MeV},
\qquad
\Gamma_{a_0(1700)} = 134\pm17_{\mathrm{stat.}}\pm61_{\mathrm{syst.}}~\mathrm{MeV},
\label{eq:lhcb}
\end{equation}
with a significance of $12.7\sigma$~\cite{LHCb:2023evz}. The
width carries a large systematic uncertainty, which reflects the
correlation between the $a_0$ line shape, the $K_0^*(1950)$ amplitude,
and the description of the $K\pi$ $S$-wave. It is a warning sign that the
quoted central value should not be over-interpreted.

\subsection{Compilation and the Nature of the Disagreement}

\begin{table}[htbp]
\caption{Experimental determinations of the $a_0(1710)$ parameters. The errors are statistical and systematic, in that order. The PDG
average includes a scale factor.}
\label{tab:exp}
\small
\begin{tabularx}{\textwidth}{@{}p{2.4cm}p{3.2cm}p{2.2cm}p{2.0cm}X@{}}
\toprule
Experiment & Reaction (channel) & Mass (MeV) & Width (MeV) & Significance Comment \\
\midrule
BaBar~\cite{BaBar:2021fkz} & $\eta_c\to\eta\pi^+\pi^-$ ($\eta\pi$) & $1704\pm5\pm2$ & $110\pm15\pm11$ & first observation\\
BESIII~\cite{BESIII:2021anf} & $D_s^+\to K_S^0K_S^0\pi^+$ ($K\bar K$) & $1723\pm11\pm2$ & $140\pm14\pm4$ & $>10\sigma$\\
BESIII~\cite{BESIII:2022npc} & $D_s^+\to K_S^0K^+\pi^0$ ($K\bar K$) & $1817\pm8\pm20$ & $97\pm22\pm15$ & $>10\sigma$ \\
LHCb~\cite{LHCb:2023evz} & $\eta_c\to K_S^0K\pi$ ($K\bar K$) & $1736\pm10\pm12$ & $134\pm17\pm61$ & $12.7\sigma$; large syst.\\
PDG average~\cite{ParticleDataGroup:2026mpi} & --- & $1713\pm19$ & $107\pm 15$ & \\
\bottomrule
\end{tabularx}
\end{table}

\begin{figure}[htbp]
\centering
\includegraphics[scale=1.3]{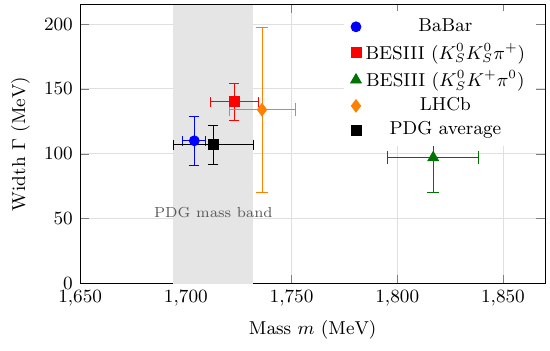}
\caption{Compilation of the four determinations of the $a_0(1710)$
mass and width (BaBar~\cite{BaBar:2021fkz}, BESIII~\cite{BESIII:2021anf,BESIII:2022npc},
and LHCb~\cite{LHCb:2023evz}) in the mass--width plane. Statistical and systematic errors have been added in quadrature. The grey band is the PDG mass average, $1713 \pm 19$~MeV.}
\label{fig:compilation}
\end{figure}

We summarize the four determinations together with the PDG average values for the mass and width of the $a_0(1710)$ resonance in Table~\ref{tab:exp}. Meanwhile, Fig.~\ref{fig:compilation} displays them in the mass--width plane. The mass values span from $1704$ to $1817$~MeV, a range of $113$~MeV difference, while the individual widths are from $97$ to $140$~MeV. In other words, the disagreement in mass is comparable to the width of the state, and the disagreement in width is comparable to the width itself.

 It is notable that in the $D_s^+\to K_S^0K^+\pi^0$ decay, the $K_S^0K^+$ system
sits close to the upper kinematic boundary, where the phase space
vanishes and an enhancement can be pushed upward or squeezed in width
by the boundary alone~\cite{BESIII:2022npc}. 
If the enhancement at $1817$~MeV is a distinct state, there will be two isovector scalars in this region, and thedisagreement between experiments is partly a disagreement about which
state dominates each sample.

The RPP provides an average mass of $1713\pm19$~MeV and an average width of $107\pm15$~MeV~for the $a_0(1710)$ state \cite{ParticleDataGroup:2026mpi}. However, the structure information is encoded in the pole position and in the couplings, not in the averaged values of the peak parameters, thus the following theoretical section compares predictions at the level of poles and couplings rather than at the level of peak parameters.

\section{Theoretical Interpretations}
\label{sec:theory}

\subsection{Preliminaries: Poles, Peaks, and Couplings}

Before comparing models, it is necessary to fix what is being compared. A resonance is a pole of the scattering amplitude on the appropriate
unphysical sheet, and its position $\sqrt{s_R} = M_R-\mathrm i\,\Gamma_R/2$ is a property of the amplitude, independent of the reaction used to produce it. A peak in an invariant-mass distribution is not a pole: its position depends on the production mechanism, on interference with other amplitudes and on the phase space, all of which differ between the {\it BABAR}, BESIII, and LHCb measurements of Section~\ref{sec:exp}~\cite{ParticleDataGroup:2026mpi,Achasov:2023izs}. Most of the theoretical work reviewed below is formulated in terms of poles---either as poles of a coupled-channel $T$ matrix generated by vector--vector or pseudoscalar--pseudoscalar interactions, or as
$s$-channel poles in a quark-model or bag-model spectrum---while most of the experimental works are formulated in terms of peak parameters.
A meaningful comparison therefore requires either extracting poles from the data or, conversely, folding the model poles through the specific production amplitude. 

\subsection{The Conventional Quark-Model Assignment}

In the constituent-quark models, the $0^{++}$ mesons form $^3P_0$ nonets labeled by the radial quantum number $n$. The
$1\,^3P_0$ nonet is usually identified with $f_0(1370)$, $a_0(1450)$,
$K_0^*(1430)$, and $f_0(1710)$, with the $f_0(1710)$ being dominantly
$s\bar s$~\cite{ParticleDataGroup:2026mpi}. In this scheme the $a_0(1710)$ cannot belong
to the same nonet as the $a_0(1450)$: it must be a member of the
next radial excitation, $2\,^3P_0$, whose isoscalar and isovector
members are expected in the energy range of 1.7--1.9~GeV~\cite{Godfrey:1985xj,Barnes:1996ff}.

 In the $^3P_0$ decay model, the decay amplitude of a $q \bar{q}$ state is proportional to the $P$-wave momentum of the emitted quark--antiquark pair, so the width grows rapidly with the $q\bar{q}$ resonance mass once multi-pion channels open. In the calculation of Ref.~\cite{Wang:2017pxm}, an isovector scalar placed at $1744$~MeV acquires a total width of $364$~MeV, dominated by $\pi b_1(1235)$ ($213$~MeV) followed by $\rho\omega$ ($60$~MeV), $\pi f_1(1285)$ ($39$~MeV), and $\eta\pi(1295)$ ($21$~MeV), with the $\eta\pi$ and $K\bar K$ channels contributing only $8$~MeV and $1$~MeV, respectively~\cite{Wang:2017pxm}. 
However, if the mixture with coupled-channel dynamics is considered, the physical state could be narrower than the bare $2\,^3P_0$ state~\cite{Hao:2024ptu,Yang:2023tvc,Hao:2026ppm,Hao:2025vmw}.

In addition, a different organizing principle is offered because the BESIII abtained the $a_0$ mass 1817~MeV in the $K_S^0 K^+$ channel~\cite{BESIII:2022npc} (denoted as $a_0(1817)$ in that paper).
In Ref.~\cite{Guo:2022xqu}, it is found that the $a_0(980)$,
$a_0(1450)$, and the $a_0(1817)$ fall on a linear
trajectory in the $(J,M^2)$ plane, and that their two-body OZI-allowed
strong decays are consistent with the assignment of all three states
to the same isovector scalar family. In this scheme the
$a_0(1817)$ is the second radial excitation of the $a_0(980)$, and the
next member, denoted $a_0(2115)$, is predicted at about
$2115$~MeV~\cite{Guo:2022xqu}. A parallel trajectory containing
$f_0(980)$, $X(1812)$, and $f_0(2100)$ is proposed for the isoscalar
sector.
It is also notable that $X(1812)$ was observed in the process $J/\psi \to \gamma\phi\omega$ by the BESIII Collaboration~\cite{BES:2006vdb,BESIII:2012rtd}, and the enhancement near the $\phi\omega$ threshold, associated to $X(1812)$, could be described by the reflection of $f_0(1710)$, as discussed in Ref.~\cite{MartinezTorres:2012du}.

\subsection{The Compact Tetraquark Interpretation}

The oldest alternative is that the scalar mesons are compact
four-quark states. Jaffe's original observation was that a
$q^2\bar q^2$ nonet has the right inverted mass ordering to accommodate
the light scalar states~\cite{Jaffe:1976ig}, and the idea has been
extended to the heavier scalars through the MIT-bag classification of
$q^2\bar q^2$ states into the $\bar 9$ and $36$ multiplets.
Achasov and Shestakov have recently applied this classification to the
$a_0(1700/1800)$~\cite{Achasov:2023izs}. Their analysis makes two points
that are relevant here. First, a four-quark state in this mass region
couples strongly to vector-vector channels ($K^*\bar K^*$, $\rho\phi$,
$\rho\omega$), and this coupling reshapes the line shape observed in
the pseudoscalar-pseudoscalar channels ($K\bar K$, $\eta\pi$, $\eta\pi'$). Second,
whether the reshaping is visible depends on where the mass sits
relative to the vector-vector thresholds: for $m_{a_0}\approx1700$~MeV the
effect can be hidden over a wide range of coupling strengths, so the
existing data cannot settle the question by the line shape
alone~\cite{Achasov:2023izs}. Their conclusion is operational rather than
spectroscopic: the decisive measurement is the direct observation of
$a_0(1700/1800) \to K^*\bar K^*$, $\rho\phi$, $\rho\omega$.

Therefore, the tetraquark picture and the molecular picture share a
common prediction of strong coupling to vector-vector channels, but they differ in the meaning of the coupling. 
In the tetraquark case, the vector-vector channels are
decay channels of a compact object, while in the molecular case they are the constituents of a resonance. 
To distinguish these two pictures, either a measurement of radius-sensitive observables (form factors, radiative decays, two-photon couplings) or a precise determination of the spectrum is required, since a compact tetraquark multiplet predicts accompanying states with definite mass relations that a molecule does not.

\subsection{Molecular and Dynamically Generated States}

The most popular interpretation of the $a_0(1710)$ is that it is a hadronic molecule of two vector mesons, generated dynamically by the $S$-wave interaction of the $\rho\omega$, $\rho\phi$, and $K^*\bar K^*$ channels. The framework is the hidden-gauge Lagrangian of Bando, Kugo, and Yamawaki~\cite{Bando:1987br}, used in a coupled-channel unitary approach in which the vector-vector interaction is iterated to all orders. 
In this approach, the resonances are not introduced by hand: they appear as poles of the unitarized amplitude, and their couplings to the
constituent channels are computed rather than fitted.

The first prediction of an isovector state related to the $a_0$ above 1~GeV came from Geng and Oset, who found a pole at about $1777$~MeV with a width of about $148$~MeV, accompanied by an isoscalar partner at about $1721$~MeV with a width of about $133$~MeV~\cite{Geng:2008gx}, that was naturally associated in Ref.~\cite{Geng:2008gx} to the $f_0(1710)$ resonance. The
near-degeneracy of the two poles is a common feature of the
vector-vector interaction and is the molecular counterpart of the
partner argument: the interaction generates both isospin channels at
once. In addition, the slightly weaker interaction in the isospin 1 channel naturally
generates a state with a smaller binding energy, and therefore a larger mass. The spin-flavor symmetric coupled-channel studies of
Garc\'ia-Recio and collaborators reach a similar conclusion, with an
isovector pole close to $1760$~MeV whose width is considerably
smaller, of the order of a few tens of MeV~\cite{Garcia-Recio:2010enl,Garcia-Recio:2013uva};
the difference between the two calculations illustrates how strongly
the predicted width depends on the regularization and on the channel
set.

Wang and Zou carried out a systematic coupled-channel study of the
isovector sector with the $\rho\omega$, $\rho\phi$, $K^*\bar K^*$, $\eta\pi$, and
$K\bar K$ channels, and found a pole at about
$(1.72-0.10\,\mathrm i)$~GeV for a cutoff of 1~GeV, with partial widths
into $\rho\omega$, $K\bar K$, and $\eta\pi$ in the ratio approximately
$1:1:1$ and a total width of about $200$~MeV~\cite{Wang:2022pin}.
Varying the cutoff moves the pole between about
$(1.69-0.11\,\mathrm i)$~GeV and $(1.76-0.09\,\mathrm i)$~GeV, which
quantifies the model dependence of the predicted line
shape~\cite{Wang:2022pin}. The same group applied the coupled-channel
machinery to the isoscalar sector and interpreted the $f_0(1710)$ as
the corresponding $K^*\bar K^*$ molecule~\cite{Wang:2019niy,Wang:2021jub}.
The molecular picture has been extended to the two-body strong decays of the scalar and tensor states~\cite{Shen:2024jfr}, to the two-photon
production of the isoscalar and isovector members~\cite{Yang:2024wzp},
and to the weak decays of charmed mesons~\cite{Dai:2021owu,Zhu:2022wzk,Wang:2023aza}. 
These extensions form the bulk of the production predictions collected in Section~\ref{sec:prod}.


Because the $a_0(1710)$ and the $f_0(1710)$ are nearly degenerate and
share decay channels, $a_0(1710)-f_0(1710)$ mixing is expected whenever
isospin symmetry is broken---by the quark-mass difference, by
electromagnetic effects, or by the different coupling of the two
states to the $K\bar K$ and $\rho\omega$ channels. Peng, Liang, Xiong,
and Xiao incorporated this mixing in a chiral-unitary treatment of
$D_s^+\to K_S^0K_S^0\pi^+$ with eleven coupled channels, and found that
a simultaneous description of the $K_S^0K_S^0$ and $K_S^0\pi^+$
spectra requires both the $S(980)$ and the $S(1710)$ amplitudes, with
the mixing producing a two-peak structure in the $K_S^0K_S^0$
distribution~\cite{Peng:2024ive}. The two peaks are not two resonances:
they are the two eigenstates of the mixed system, and their separation
is governed by the mixing amplitude. It makes a specific prediction---a double-hump line shape whose
separation depends on the channel---that can be tested with the higher-statistics samples now becoming available.

\subsection{Comparison of the Interpretations}

\begin{figure}[htbp]
\centering
\includegraphics[scale=1]{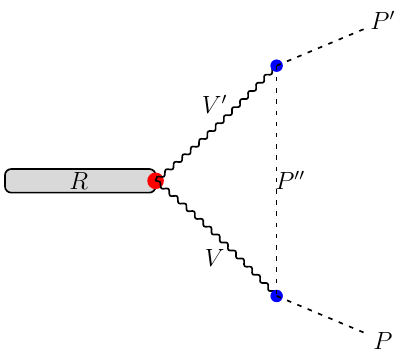}
\caption{A molecular state coupled to the pair of vectors ($VV'$) decays into a pair of pseudoscalar mesons ($PP'$) via the loop mechanisms.}
\label{fig:loop}
\end{figure}

Table~\ref{tab:theory} summarizes the interpretations, 
predictions for mass (or the pole position)  and width, characteristic
decay pattern of $a_0(1710)$, and the measurement that would discriminate them.

\begin{table}[htbp]
\caption{Theoretical interpretations and of the $a_0(1710)$. The quoted masses and widths are model
predictions or pole parameters, not measured peak parameters.}
\label{tab:theory}
\footnotesize
\begin{tabularx}{\textwidth}{@{}p{2.5cm}p{2.6cm}p{2.3cm}p{1.9cm}Y@{}}
\toprule
Picture & Representative works & Pole / mass (MeV) & Width (MeV) & Characteristic prediction\\
\midrule
$2\,^3P_0$ $q\bar{q}$ & \cite{Godfrey:1985xj,Barnes:1996ff,Wang:2017pxm} & $1744$  & $\sim364$ & (broad; $\pi b_1(1235)$ and $\rho\omega$ dominate)\\
$3\,^3P_0$  $q\bar{q}$ & \cite{Guo:2022xqu} & $1817$  & 150-350 & (predicts $a_0(2115)$)\\
Compact tetraquark & \cite{Jaffe:1976ig,Achasov:2023izs} & $1.7$--$1.8$ & 150-300 & (strong $K^*\bar K^*$, $\rho\phi$, $\rho\omega$ coupling)\\
$K^*\bar K^*$ molecule & \cite{Geng:2008gx,Garcia-Recio:2010enl,Garcia-Recio:2013uva,Wang:2022pin,Wang:2021jub,Shen:2024jfr,Peng:2024ive} & $1.72$--$1.78$ & $50$--$200$ & (partner $f_0$ near $1.72$)\\
\bottomrule
\end{tabularx}
\end{table}

Two observations follow from Table~\ref{tab:theory}. First, the models agree on the
existence of an isovector scalar in the 1.72--1.78~GeV region and
disagree mainly on its width and on its dominant decay channels. Since
the width is the quantity that the experiments determine least well,
the current data do not discriminate between them. 
Second, the decay pattern provides important clues about the nature of the state: a quark-model $a_0(1710)$ decays preferentially into
$\pi b_1$ and $\rho\omega$, whereas a tetraquark decays into $K^*\bar K^*$, $\rho\phi$ and $\rho\omega$, and a molecular state couples strongly to the pair of vectors ($\rho\omega$, $\rho\phi$ or $K^*\bar K^*$) and decays preferentially into the pair of pseudoscalar mesons via the loop mechanisms as depicted in Fig.~\ref{fig:loop}.

\section{Production Processes as Search Channels}
\label{sec:prod}

The $a_0(1710)$ state has now been seen in four processes ($\eta_c\to \eta\pi^+\pi^-$, $D_s^+\to K_S^0K_S^0\pi^+$, $D_s^+\to K_S^0K^+\pi^0$,  and $\eta_c \to K_S^0K\pi$), and a much larger number of processes has been proposed to study it. The proposals differ
in their quark-level topology, in the quantum numbers they select, and
in the coupling of the $a_0$ that they probe. It is therefore useful to
organise them by mechanism rather than by experiment, because the
mechanism determines which of the interpretations of
Section~\ref{sec:theory} is tested.

\subsection{General Considerations}


For a molecular state the natural expectation is that processes in
which two vector mesons are produced---directly or through
rescattering---show the strongest signal, because the molecule couples
most strongly to its constituents. For a compact tetraquark the same
channels are decay channels, and the signal should be similar but the
coupling ratios different. For a $2\,^3P_0$ quark-model state the
natural channels are those allowed by the $^3P_0$ vertex, with a large
$\pi b_1(1235)$ width and a smaller $K\bar K$ width. The measured
pattern of couplings is therefore the primary discriminator, and the
processes listed below provide the means of measuring it.

\subsection{Weak Decays of Charmed Mesons}

Charmed-meson decays provide the richest set of channels, because the
$D_s^+$/$D^0$ masses are just above the relevant thresholds and
the $c\to s$ and $c\to u$ weak transitions populate different
combinations of light quark pairs.

\textbf{$D_s^+\to K_S^0K_S^0\pi^+$ and
$K_S^0K^+\pi^0$.}
These are the two channels in which BESIII observed the state
directly~\cite{BESIII:2021anf,BESIII:2022npc}. Theoretically they have been
treated with the chiral-unitary approach, in which the $K^*\bar K^*$ pair
produced in the weak decay rescatters through the $S$-wave interaction
and generates the $a_0(1710)$~\cite{Zhu:2022wzk,Dai:2021owu,Wang:2023aza,Peng:2024ive}.
The model
reproduces the enhancement near 1.7~GeV and, importantly, predicts the
correct relative normalization of the two projections. The same
framework applied to $D_s^+\to K_S^0K^+\pi^0$ reproduces the observed
spectrum with an $a_0(1710)$ of mass near 1.71~GeV rather than
1.82~GeV~\cite{Wang:2023aza}, which is one of the arguments in favor of
the lower mass.

\textbf{$D_s^+\to\rho^+\phi$ and
$D_s^+\to\rho^+\omega$.}
These two decays are a particularly clean test. The $\rho^+\phi$ mode
proceeds through external $W$ emission, whereas the $\rho^+\omega$ mode
cannot proceed through either external or internal emission and was
therefore attributed by BESIII to $W$
annihilation~\cite{BESIII:2025owp}. Song, Yang, and Oset showed that the
observed rate of $\rho^+\omega$ is naturally obtained once the
final-state interaction of the $\rho^+\phi$, $\rho^+\omega$, and
$K^*\bar K^*$ channels is included, with the $a_0(1710)$ generated by
that interaction providing the enhancement~\cite{Song:2025tog}. The
lesson is twofold: the $W$-annihilation classification is not
necessary, and the $\rho\omega$ channel is a direct probe of the
molecular coupling. Both decays have been measured by BESIII so that the
prediction can be tested channel by channel.

\textbf{$D^0\to\rho^0\phi$ and
$D^0\to\omega\phi$.}
The related branching fractions in RPP are
$\mathcal B(D^0\to\omega\phi)=(6.5\pm 1.0)\times 10^{-4}$ and
$\mathcal B(D^0\to\rho^0\phi;\,\phi\to K^+K^-)=(6.9\pm0.6)\times 10^{-4}$, which give a ratio of $\mathcal B(D^0\to\rho^0\phi)/\mathcal B(D^0\to\omega\phi) \simeq 2$ given that $\mathcal B(\phi\to K^+K^-)=(49.1\pm 0.5)\%$~\cite{Ikeno:2024hiw}.
Ikeno, Jia, Liang, and Oset showed that this
ratio is explained by the different coupling of the two channels to
the $a_0(1710)$ and $f_0(1710)$ resonances generated in the
$K^{*}\bar{K}^{*}$ rescattering, with the $a_0(1710)$ dominating the
$\rho^0\phi$ amplitude~\cite{Ikeno:2024hiw}. This is one of the few places
where the $a_0(1710)$ and the $f_0(1710)$ enter the same observable with
comparable strength, and where their interference can be measured. The
polarization structure of $D^0\to VV$ decays, which controls how the
two vector mesons combine in these modes, has itself been analyzed in
some detail~\cite{Cao:2023csx}, and it provides the framework within
which the $\rho\phi/\omega\phi$ ratio should be interpreted.

\textbf{$D^+\to\pi^0\pi^+\eta$.}
The Cabibbo-suppressed decay $D^+\to\pi^0\pi^+\eta$ contains both the
$a_0(980)$ and the $a_0(1710)$ in the $\pi\eta$ channel, and the
BESIII amplitude analysis of $D_s^+\to\pi^+\pi^0\eta$ has already
established the technique~\cite{BESIII:2019jjr}. Zhang and collaborators
have calculated the two $a_0$ contributions and shown that the
interference between them is sensitive to the relative phase of their
couplings~\cite{Zhang:2025lur}. Because the $a_0(1710)$ enters here
through $\pi\eta$ rather than through $K\bar K$, this channel probes a
different combination of couplings from the $D_s$ modes. The same
$\pi\eta$ system has been used to constrain the nature of the
$a_0(980)$ in $D_s^+\to\pi^+\pi^0\eta$~\cite{Molina:2019udw}, and the
interplay of the $a_0(980)$ and $a_0(1710)$ has also been studied in
$D_s^+\to\pi^0K^+K_S^0$~\cite{Zhu:2022guw}; the two analyses together show
that the light and heavy $a_0$ states can be separated in these
three-body decays even when their masses are far apart.

\subsection{Charmonium Decays}

Charmonium decays offer large samples, clean experimental
environments and, in the radiative modes, a gluon-rich initial state
that is favorable to the production of states with a glueball
component.

\textbf{$\eta_c\to\eta\pi^+\pi^-$.}
This is the {\it BABAR} channel of Eq.~\eqref{eq:babar} and the only
determination based on the $\eta\pi$ final state~\cite{BaBar:2021fkz}.
Because $\eta_c$ is an isoscalar, the $\eta\pi^+\pi^-$ final state
receives contributions from both $a_0$ and $f_0$ amplitudes, and the
Dalitz analysis separates them through their different interference
patterns.

\textbf{$\eta_c\to K^0K^+\pi^-$.} This decay is investigated within the chiral-unitary approach, where the $K^*\bar K^*$ rescattering generating
the $a_0(1710)$, and predicted the $K^0K^+$ and $K^0\pi^-$ mass distributions~\cite{Ding:2023eps}. A dip structure was predicted around 1.8~GeV, associated with the $a_0(1710)$ in the $\bar{K}^0K^+$ invariant mass distribution~\cite{Ding:2023eps}, which is consistent with the  {\it BABAR}~\cite{BaBar:2015kii,BaBar:2014asx} and LHCb measurements~\cite{LHCb:2023evz}. The branching fractions of $\eta_c$ to
$K^+K^-\pi^0$ and $K_S^0K^\pm\pi^\mp$ have been measured by BESIII~\cite{BESIII:2019eyx}, which provides the normalization needed to
convert the prediction into an observable rate.

\textbf{$J/\psi\to K^0K^+\rho^-$.}
Ding, Wang, Li, Geng, and Xie extended the same framework to
$J/\psi\to K^0K^+\rho^-$, where the $VV$ pair and the $\rho$
meson are produced in the radiative decay of the charmonium
state~\cite{Ding:2024lqk}, followed by the $a_0(1710)$ generated from the $VV$ interaction. The predicted signal is a peak in the
$K\bar K$ mass distribution at the $a_0(1710)$ mass, with a
characteristic interference pattern against the non-resonant
$K\bar K$ amplitude.

\textbf{$J/\psi\to\phi K^+K^-$.}
Abreu, Wang, and Oset studied this decay and found that the
$K^+K^-$ mass distribution carries the trace of an isovector scalar
near 1780~MeV, which they identify with the state reported by
BESIII~\cite{Abreu:2023xvw}. The $\phi$ meson selects the $s\bar s$
component of the final state, so this channel is particularly
sensitive to the interplay between the $a_0(1710)$ and the
$f_0(1710)$.

\textbf{$J/\psi\to\rho^+\rho^-\omega$ and
$J/\psi\to\gamma\rho^0\omega$.}
Lyu, Roca, and Oset computed both the strong and the radiative decays
with $S$-wave $K^*\bar K^*$, $\rho\omega$, and $\rho\phi$ final-state
interactions, and predicted a clear peak near 1.8~GeV in the
$\rho\omega$ invariant mass in both channels~\cite{Lyu:2026tdj}. These are
the cleanest examples of a prediction in which the $a_0(1710)$
appears through its $\rho\omega$ coupling, and they are within reach
of BESIII, Belle~II and the planned Super Tau-Charm Facility (STCF).

\subsection{Two-Photon Production}

Two-photon fusion is the traditional tool for classifying
$C=+$ states, and it has a specific virtue here: the $\gamma\gamma$
coupling of a compact state is proportional to the square of its
charge-weighted wave function, whereas for a molecule it is generated
by the constituent vector mesons and is therefore suppressed by the
loop~\cite{Dai:2014lza,Dai:2014zta,Wang:2020elp}. Yang, Wang, Wu, and Zou estimated the cross sections for
$\gamma\gamma\to a_0(1710)\to\omega\pi\pi$ and
$\gamma\gamma\to a_0(1710)\to\phi\pi\pi$ in the molecular picture,
where the $f_0(1500)$ and $f_0(1710)$ are $\rho\rho$ and $K\bar K$
molecules and the $a_0(1450)$ and $a_0(1710)$ are their isovector
partners, and found that the SuperKEKB luminosity is sufficient for
their observation~\cite{Yang:2024wzp}. The measurement of the two-photon
width would be a direct test of the molecular assignment, since a
compact tetraquark and a $2\,^3P_0$ quark state have different
$\gamma\gamma$ couplings.

\subsection{Hadroproduction}

Hadronic beams provide access to the $a_0(1710)$ through
strangeness-exchange reactions. Wang, Zhou, and Liu studied
$K^-p\to\Lambda\,a_0(1817)$ in a Reggeized treatment, with the
$a_0(1817)$ coupling to the $K^*$ trajectory, and showed that the
resulting cross sections are of the order of a few microbarns at
J-PARC energies~\cite{Wang:2023lia}. The reaction is sensitive to the
$K\bar K$ coupling of the state.

\subsection{\texorpdfstring{$B$}{B} Decays}

The LHCb determination itself uses $B^+\to(K_S^0K\pi)K^+$~\cite{LHCb:2023evz},
and this channel has two advantages over the $e^+e^-$ and
two-photon channels: the $B$ sample is large, and the $K_S^0K\pi$
system can be analysed in both the $\eta_c(1S)$ and $\eta_c(2S)$
windows, which provides an internal cross-check of the amplitude
model. The same strategy can be applied to other $B$ decay modes with
a $K\bar K$/$\eta\pi$ pair in the final state, such as $B\to J/\psi K$ followed
with the $J/\psi$ decays.

\subsection{Summary of the Channels}

Table~\ref{tab:prod} lists the processes discussed above, their
mechanisms, their present status and the observable that discriminates
between interpretations. The table shows that the field has moved from
a situation in which all channels were predictions to one in which
about half of them have been measured, and that the measured channels
already cover the three most informative couplings: $K\bar K$
($D_s$ and $\eta_c$ decays), $\rho\omega$ ($D_s\to\rho^+\omega$ and
$D^0\to\rho^0\phi$) and $\eta\pi$ ($\eta_c\to\eta\pi^+\pi^-$).

\begin{table}[htbp]
\caption{Production processes proposed for the study of the
$a_0(1710)$, with their mechanisms, present status, and the
discriminating observable. ``Measured'' means that the channel has
been analysed experimentally; ``predicted'' means that only a
theoretical calculation exists.}
\label{tab:prod}
\footnotesize
\begin{tabularx}{\textwidth}{@{}p{3.3cm}p{4.3cm}p{1.7cm}Y@{}}
\toprule
Process & Mechanism / framework & Status & Discriminating observable\\
\midrule
$D_s^+\to K_S^0K_S^0\pi^+$ & $K\bar K$ rescattering, chiral unitary~\cite{Zhu:2022wzk,Dai:2021owu,Peng:2024ive} & measured~\cite{BESIII:2021anf} & $K_S^0K_S^0$ line shape, interference with $K^*$\\
$D_s^+\to K_S^0K^+\pi^0$ & same~\cite{Wang:2023aza} & measured~\cite{BESIII:2022npc} & peak position vs boundary\\
$D_s^+\to\rho^+\phi$ & external $W$ emission~\cite{Song:2025tog} & measured~\cite{BESIII:2025owp} & $\rho\phi$ mass spectrum\\
$D_s^+\to\rho^+\omega$ & FSI of $\rho\phi$, $\rho\omega$, $K^*\bar K^*$~\cite{Song:2025tog} & measured~\cite{BESIII:2025owp} & $\rho\omega$ coupling\\
$D^0\to\rho^0\phi,\omega\phi$ & $K^*K^*$ rescattering~\cite{Ikeno:2024hiw} &  BFs~\cite{Ikeno:2024hiw} & $\rho\phi/\omega\phi$ ratio\\
$D^+\to\pi^0\pi^+\eta$ & $a_0(980)$--$a_0(1710)$ interference~\cite{Zhang:2025lur} & predicted & $\pi\eta$ line shape\\
$\eta_c\to\eta\pi^+\pi^-$ & Dalitz analysis~\cite{BaBar:2021fkz} & measured~\cite{BaBar:2021fkz} & $\eta\pi$ coupling\\
$\eta_c\to K^0K^+\pi^-$ & $K\bar K$ rescattering~\cite{Ding:2023eps} & predicted & $K^0K^+$ spectrum\\
$J/\psi\to K^0K^+\rho^-$ & $K\bar K$ rescattering~\cite{Ding:2024lqk} & predicted & $K\bar K$ peak\\
$J/\psi\to\phi K^+K^-$ & $s\bar s$ selection~\cite{Abreu:2023xvw} & predicted & $a_0$--$f_0$ interference\\
$J/\psi\to\rho^+\rho^-\omega$, $\gamma\rho^0\omega$ & $\rho\omega$ FSI~\cite{Lyu:2026tdj} & predicted & $\rho\omega$ peak at 1.8~GeV\\
$\gamma\gamma\to\omega\pi\pi,\phi\pi\pi$ & molecular $\gamma\gamma$ coupling~\cite{Yang:2024wzp} & predicted & two-photon width\\
$K^-p\to\Lambda a_0(1817)$ & Regge exchange~\cite{Wang:2023lia} & predicted & $t$-dependence, trajectory\\
$B^+\to(K_S^0K\pi)K^+$ & Dalitz analysis~\cite{LHCb:2023evz} & measured~\cite{LHCb:2023evz} & high-statistics line shape\\
\bottomrule
\end{tabularx}
\end{table}

\section{Summary and Outlook}
\label{sec:outlook}

\subsection{What Is Established}

Four independent amplitude analyses now require an isovector scalar
resonance with $I^G(J^{PC})=1^-(0^{++})$ in the region of 1.7--1.8~GeV,
coupling to both $K\bar K$ and $\eta\pi$. The {\it BABAR}, BESIII, and LHCb
determinations agree that the state exists, that it is broad
($\Gamma\ge100$~MeV in three of four measurements), and that it is
produced in weak and radiative decays of charmonium and charmed
mesons. This much can be regarded as established, and it is sufficient
to settle one longstanding question: an isovector scalar does exist in
the mass region where the $f_0(1710)$ sits, so the $f_0(1710)$ cannot
be an unmixed glueball.

\subsection{What Is Not}

The first is the pole position. The measured peak masses span
$1704$--$1817$~MeV, and no single Breit--Wigner parametrization
describes all four data sets simultaneously. Whether this reflects a
poorly understood line shape, a channel-dependent production
amplitude, or the existence of two states is not yet settled. The
coupled-channel analyses of Refs.~\cite{Achasov:2023izs,Peng:2024ive} suggest
that a single pole can produce very different peak positions in
different channels.

The second is the internal structure. The molecular picture, the
compact tetraquark picture, and the $2\,^3P_0$ quark-model assignment
all accommodate a state in this region, and they differ in their
predictions for the coupling ratios and for the two-photon width.
Criteria for distinguishing such pictures, and the lattice
determinations of the meson--meson amplitude have been discussed in
Ref.~\cite{Briceno:2015rlt}.
The measured ratios are not yet precise enough to discriminate: the
$K\bar K$ coupling is well measured, the $\rho\omega$ coupling is
measured indirectly through $D_s^+\to\rho^+\omega$ and
$D^0\to\rho^0\phi$, and the $\eta\pi$ coupling is measured only in the
BaBar channel.

The third is the relation to the $f_0(1710)$. If the two states are
nearly degenerate and mix, the physical eigenstates are combinations,
and the observed masses and widths are not the bare ones. A
measurement of the mixing would require a simultaneous amplitude
analysis of both isospin channels in the same final state, which has
not yet been performed.

\subsection{Prospects at Running and Planned Facilities}

\textbf{BESIII.} The collaboration has the largest samples of
$J/\psi$, $\psi(3686)$, and $D_s^+$ in the world, and it has already
produced three of the four determinations. The immediate priorities
are (i) a combined amplitude analysis of $D_s^+\to K_S^0K^+\pi^0$ and
$D_s^+\to K_S^0K_S^0\pi^+$ with a common set of resonance parameters,
which would test whether the 1817~MeV enhancement is a separate state;
(ii) measurements of $J/\psi\to\rho^+\rho^-\omega$ and
$J/\psi\to\gamma\rho^0\omega$, where the $\rho\omega$ peak is
predicted~\cite{Lyu:2026tdj}; and (iii) a measurement of the
$D^0\to\rho^0\phi$ and $\omega\phi$ line shapes, which would test the
$a_0$--$f_0$ interference interpretation of the branching-ratio
anomaly~\cite{Ikeno:2024hiw}.

\textbf{Belle II.} The $e^+e^-$ machine at SuperKEKB provides
two-photon collisions with high luminosity and a large $B$ sample,
together with a broad programme in exotic
hadrons~\cite{Belle-II:2018jsg}.
The two-photon channel $\gamma\gamma\to\omega\pi\pi$,
$\phi\pi\pi$ is the most direct test of the molecular
assignment~\cite{Yang:2024wzp}, because the two-photon coupling of a
molecule is calculable and small, while that of a compact state is
larger. Belle~II can also repeat the {\it BABAR} $\eta_c\to\eta\pi^+\pi^-$
analysis with a much larger sample and thus reduce the dominant
statistical uncertainty on the $\eta\pi$ coupling.

\textbf{LHCb.} The $B$ factories provide the largest samples of
$b$-hadron decays and the best mass resolution. The LHCb measurement
already has a $12.7\sigma$ significance but a width uncertainty of
about $60$~MeV; with the Run~3 and Upgrade~II data sets, and with a
simultaneous description of the $\eta_c(1S)$ and $\eta_c(2S)$ regions,
this uncertainty can be reduced to the level of the statistical error
of the $e^+e^-$ experiments. LHCb can also search for the $a_0(2115)$
predicted by the Regge assignment~\cite{Guo:2022xqu} in
$B\to(K\bar K\pi)K$ and in $B\to J/\psi K\bar K$.

\textbf{Hadroproduction.} J-PARC and, in a different kinematic regime,
COMPASS-type experiments can test the $K^-p\to\Lambda a_0$ channel
predicted in Ref.~\cite{Wang:2023lia}. The measurement is
statistics-limited but has a distinct advantage: it probes the
$K\bar K$ coupling in a reaction where the production mechanism is
under Regge control.

\textbf{STCF.} A Super Tau-Charm Facility would provide an
$e^+e^-$ sample at $\sqrt s$ between 2 and 7~GeV that is two orders of
magnitude larger than the present BESIII sample, together with
threshold scans and a clean environment~\cite{Achasov:2023gey}. The
consequences for the $a_0(1710)$ are direct: the $J/\psi$ and
$\psi(3686)$ radiative samples would allow a determination of the
line shape with sub-percent statistical errors; the $D_s$ samples
would allow a four-dimensional amplitude analysis with the
$K\bar K$, $\eta\pi$, and $\rho\omega$ channels simultaneously, and
the threshold region around the $D_s$ mass would allow a scan of the
$a_0$ production as a function of energy---something that can be done at no present experiment.

\subsection{Concluding Remarks}

The $a_0(1710)$ began as a consistency requirement---the isovector
partner that a $q\bar q$ $f_0(1710)$ must have---and has become a
laboratory for the boundary between conventional and exotic
hadrons. The four measurements now available establish its existence
but not its identity, where the mass spread of more than 100~MeV, taken
together with the model dependence of the predicted widths, means that
the pole position and the coupling ratios are still the quantities
that matter. The theoretical landscape is rich but not yet decisive:
the molecular, tetraquark, quark-model, and mixing pictures all
describe the existing data at the level of their present precision.
What distinguishes them is a set of concrete, measurable
quantities---the $\rho\omega$ versus $K\bar K$ coupling ratio, the
two-photon width, the $\pi b_1$ width, the presence or absence of a
second state near 1.82~GeV, and the $K_S^0K_S^0$ double-hump
structure---that the next generation of experiments at BESIII,
Belle~II, STCF, and LHCb can address.
If the history of the light scalar mesons is any guide, the issue will not be settled by a single measurement, but rather by the consistency of several independent measurements. The $a_0(1710)$ is now in the fortunate position of being a sufficiently well-defined problem that it can be addressed through a coordinated experimental programme.

\vspace{6pt}

\authorcontributions{Conceptualization, all authors; 
investigation, all authors; writing---original
draft preparation, E.W.; writing---review and editing, all authors. All
authors have read and agreed to the published version of the
manuscript.}

\funding{We are deeply grateful to Professor Eulogio Oset for carefully reading the manuscript and for his helpful suggestions, which greatly improved this work.
This work is supported by the National Key R\&D Program of China (Nos. 2024YFE0105200 and 2023YFA1606703), the National Natural Science Foundation of China under Grant Nos. 12475086, 12688101, 12192263, 12205075, 12575094, 12435007, W2543006, 12361141819, 12575081, and 12365019.
}

\institutionalreview{Not applicable.}

\informedconsent{Not applicable.}

\dataavailability{
No new data were created;
all numerical values quoted in this review are taken from the cited
publications.}

\conflictsofinterest{The authors declare no conflicts of interest.}

\abbreviations{Abbreviations}{%
The following abbreviations are used in this manuscript:\\

\noindent 
\begin{tabular}{@{}ll}
QCD & Quantum chromodynamics\\
PDG & Particle Data Group\\
FSI & Final-state interaction\\
OZI & Okubo--Zweig--Iizuka\\
STCF & Super Tau-Charm Facility\\
\end{tabular}}


\externalbibliography{yes}
\bibliography{references}

\end{document}